\documentclass[aps,pra,reprint,amsmath,amssymb,superscriptaddress,floatfix]{revtex4-2}

\usepackage{graphicx}
\usepackage{braket}
\usepackage{booktabs}
\usepackage{amsthm}
\usepackage[colorlinks=true,linkcolor=blue,citecolor=blue,urlcolor=blue]{hyperref}

\newcommand{\dket}[1]{|#1\rangle\!\rangle}
\newcommand{\dbra}[1]{\langle\!\langle #1|}
\newcommand{\Tr}{\mathrm{Tr}}
\newcommand{\id}{\mathbb{I}}
\newcommand{\cU}{\mathcal{U}}
\newcommand{\E}{\mathbb{E}}
\newcommand{\cs}{\mathrm{c}\text{-}}
\newtheorem{theorem}{Theorem}
\newtheorem{proposition}{Proposition}
\newtheorem{lemma}{Lemma}
\theoremstyle{remark}
\newtheorem{remark}{Remark}
\newcommand{\Si}{\operatorname{Si}}
\newcommand{\btau}{\boldsymbol{\tau}}
\newcommand{\Dopt}[1]{\bar\Delta_n^{\rm opt}(#1)}
\newcommand{\Dec}{\bar\Delta_n^{\rm ec}}
\newcommand{\str}{\sigma_{\rm tr}}

\begin{document}

\title{Coherent control of unknown unitary operations: phase conventions and indefinite causal order}

\author{Muzaffar Qadir Lone}
\affiliation{Quantum Dynamics Lab, Department of Physics, University of Kashmir, Srinagar-190006, India}

\date{\today}

\begin{abstract}
A controlled version of an unknown unitary channel is defined only after a matrix representative has been chosen, because the global phase of the oracle becomes a relative phase between the control branches. We distinguish a matrix-attached target, defined by the oracle matrix itself, from section-defined targets, in which a fixed phase convention assigns a representative to each channel, and we ask how well each can be implemented on average with $n$ queries by deterministic higher-order strategies, including strategies with indefinite causal order. For the matrix-attached target the average fidelity cannot exceed one half, a value already reached with a single query by classical control. For section-defined qubit targets the achievable average error is governed by the geometry of the convention. For conventions that select a special-unitary representative, the error of every strategy decreases at best inversely with the number of queries; for the nonnegative-trace convention a parallel estimate-and-control strategy attains this scaling, and we give upper and lower bounds that match up to a constant factor together with the leading behavior of the strategy. A convention whose discontinuity is confined to a set of higher codimension allows a nearly quadratic decrease, which is the fastest possible for any convention up to a logarithmic factor. Since the lower bounds assume no causal order, indefinite causal order cannot improve these scalings.
\end{abstract}

\maketitle

\section{Introduction}

Controlled-unitary operations are central to quantum information processing, underpinning, for example, controlled quantum gates and phase-estimation algorithms. Their implementation becomes fundamentally nontrivial when the unitary is available only as an unknown black-box operation. In particular, no general quantum circuit can implement a controlled version of an arbitrary unknown unitary using access only to the corresponding unitary channel \cite{Araujo2014}. The obstruction is rooted in the distinction between a unitary matrix and the physical channel it represents: $U$ and $e^{i\phi}U$ induce the same channel, whereas the controlled operators $\ket{0}\!\bra{0}\otimes\id+\ket{1}\!\bra{1}\otimes U$ and $\ket{0}\!\bra{0}\otimes\id+\ket{1}\!\bra{1}\otimes e^{i\phi}U$ are generally different, since the phase becomes relative between the two control branches \cite{Araujo2014,Thompson2013}. Thus, black-box access to the channel does not, by itself, provide the phase reference required to coherently control a chosen matrix representative. The obstruction can be circumvented when the physical device supplies additional information or structure beyond the channel description. Examples include an implementation embedded in an interferometric arrangement, where modes that bypass the device remain unaffected \cite{Araujo2014}; partially characterized, or ``grey-box,'' operations \cite{Vanrietvelde2021}; and unitaries for which a suitable root is available \cite{Dong2019}.

The limitations of controlling unknown unitaries are not merely a consequence of restricting attention to ordinary circuit architectures. Gavorov\'a, Seidel, and Touati identified a topological obstruction underlying this problem \cite{Gavorova2020}. For controlled gates defined through a general phase function $\phi(U)$, they showed that no postselected oracle circuit, irrespective of the number of queries to $U$ and $U^\dagger$, can achieve a worst-case error below $1/2$. They also extended the obstruction to the process-matrix framework, which allows higher-order transformations without a fixed causal order \cite{Oreshkov2012,Araujo2015}. They further analyzed tomography followed by control of a canonical representative, showed that every deterministic choice of representative is discontinuous, introduced the random and entangled if-clauses as achievable relaxations, and noted that average-case algorithms can be assembled from known constructions \cite{Sheridan2009,Dong2019}, leaving their efficiency open. Random-phase implementations of controlled operations are discussed in Refs.~\cite{Sheridan2009,TangWright2025}, and exact controllability of restricted gate sets in Ref.~\cite{Bisio2016}. What these results do not provide is a quantitative statement of the performance, averaged over the unknown unitary, that can be reached for a \emph{fixed} phase convention as a function of the number of queries.

This question is particularly timely in the context of indefinite causal order. The quantum switch coherently combines different orders of operations \cite{Chiribella2013}; related processes have been shown to provide advantages in several information-processing tasks, including channel discrimination \cite{Bavaresco2021}, communication \cite{Ebler2018}, and unitary inversion \cite{Quintino2019}. Related protocols have also explored the construction of controlled gates from superpositions of the orders of known single-qubit operations \cite{Simonov2023}. These developments motivate asking whether indefinite causal order can improve the control of genuinely unknown unitary operations. Addressing this question requires care, however, because the desired controlled operation itself must be specified unambiguously: a target attached to a particular matrix representative is not the same task as one defined by a fixed phase convention on the underlying channel.

In this work we make the dependence on the representative explicit and determine how it limits the average performance. We consider two kinds of target. The first is a \emph{matrix-attached} controlled unitary, defined by the particular matrix $U$ supplied as a representative of the oracle. The second is a \emph{section-defined} target, in which a fixed measurable phase convention assigns a representative to each unitary channel. A section is a map that selects one matrix representative from each equivalence class of matrices defining the same channel. Although this resembles gauge fixing mathematically, here the selected representative defines the target operation, so changing the section changes the task rather than merely its notation.

Our results are as follows. (i) For the matrix-attached target, the average Choi fidelity is at most $1/2$ for every number of queries and every deterministic higher-order strategy; the bound is attained with one query by classical control (Sec.~\ref{sec:ceiling}). (ii) For qubit channels and the nonnegative-trace $SU(2)$ convention, a parallel estimate-and-control strategy has Haar-averaged infidelity at most $\frac12\sin[\pi/(n+3)]+\frac34\sin^2[\pi/(n+3)]$. The probability that the estimate selects the wrong lift is exactly $\E[\delta]/2\pi$, where $\delta$ is the rotation angle of the estimation error, and the infidelity behaves as $0.903/n$ to leading order (Sec.~\ref{sec:trace}). (iii) Conversely, for every $SU(2)$-valued convention and every deterministic higher-order strategy, with or without a definite causal order, the average infidelity is at least $1/[4\pi(n+1)]$. The optimal infidelity for the trace convention is therefore of order $1/n$, and indefinite causal order cannot improve the exponent (Sec.~\ref{sec:lower}). (iv) The rate depends on the convention. For an arbitrary convention the infidelity is at least $1/[50(n+1)^2]$, and the convention that makes $\bra{0}U\ket{0}$ real and positive, whose discontinuity set has codimension two, achieves $O(n^{-2}\log n)$ (Secs.~\ref{sec:lower} and \ref{sec:sigma0}).

\section{Framework}\label{sec:framework}

\subsection{Oracles and strategies}

We consider an oracle that implements the unitary channel $\cU(\rho)=U\rho U^\dagger$ on a $d$-dimensional Hilbert space. Its (unnormalized) Choi vector is $\dket{U}=\sum_i\ket{i}\otimes U\ket{i}$, defined on the input and output slot spaces $I\otimes O$. An $n$-query strategy is a higher-order map with $n$ slots, each of which is connected to the same channel $\cU$. The Choi operator $W\geq0$ of the strategy acts on $P\otimes I_1O_1\cdots I_nO_n\otimes F$, where $P$ and $F$ denote the global input and output spaces, respectively. It is the Choi operator, in the same unnormalized computational-basis convention, of the strategy regarded as a map from $P\otimes O_1\cdots O_n$ to $I_1\cdots I_n\otimes F$, so that the resulting channel is the link product of $W$ with the slot channels and has Choi operator
\begin{equation}
J(\cU)=\Tr_{IO}\!\Big[W\big(\id_{PF}\otimes(\dket{\bar U}\dbra{\bar U})^{\otimes n}\big)\Big],
\label{eq:J}
\end{equation}
where $\dket{\bar U}$ denotes the entrywise complex conjugate of $\dket{U}$. We consider causal quantum combs, which describe sequential strategies with memory \cite{Chiribella2008,Chiribella2009}, and the broader class of deterministic higher-order maps satisfying the process-matrix normalization conditions of Appendix~\ref{app:process}. The latter includes processes that need not have a fixed causal order, such as the quantum switch \cite{Oreshkov2012,Araujo2015}. We use the term \emph{deterministic higher-order map} for this full optimization class, reserving \emph{quantum switch} for that specific process. We also consider convex mixtures of combs corresponding to different slot orderings. Since every slot is filled with the same oracle and the objective is linear and invariant under permutations of the slots, such mixtures cannot outperform the best individual comb. The normalization constraints defining the deterministic higher-order strategy class are derived in Appendix~\ref{app:process}. They enter the lower bounds of Sec.~\ref{sec:lower} through the continuity property proven in Appendix~\ref{app:lower}.

\subsection{Targets and figure of merit}

Let the global system consist of a control qubit $c$ and a $d$-dimensional target system $t$, so that $P\cong F\cong\mathbb{C}^2\otimes\mathbb{C}^d$. For a unitary matrix $U$, define
\begin{align}
\cs U&=\ket{0}\!\bra{0}\otimes\id+\ket{1}\!\bra{1}\otimes U,\nonumber\\
\dket{C_U}&=\sum_{p}\ket{p}_P\otimes(\cs U)\ket{p}_F.
\end{align}
We use the unnormalized Choi convention, so a trace-preserving channel from $P$ to $F$ has $\Tr J=2d$. Its normalized Choi fidelity with the target controlled unitary is $F(J,U)=\dbra{C_U}J\dket{C_U}/(2d)^2$.

\emph{Matrix-attached target.} We first take the target to be the controlled unitary associated with the particular matrix representative $U$. The corresponding average figure of merit is $\bar F=\int d\mu(U)\,F(J(\cU),U)$, where $\mu$ is a probability measure on $U(d)$ invariant under $U\mapsto e^{i\phi}U$ for every $\phi$; the Haar measure is one example. The target therefore depends on the phase of the matrix representative, whereas the strategy can access only the channel $\cU$.

\emph{Section-defined target.} We next choose a fixed map $\sigma$, called a \emph{phase convention} or section, that assigns a matrix representative $\sigma(\cU)\in U(d)$ to each unitary channel $\cU$ in such a way that the fidelity below is a measurable function of the channel. The target is then the controlled unitary associated with $\sigma(\cU)$, and the average fidelity is $\bar F_\sigma=\int d\mu\,F(J(\cU),\sigma(\cU))$. For section-defined targets $\mu$ is always the Haar measure. We write $\bar\Delta_n=1-\bar F_\sigma$ for the average infidelity of a given $n$-query strategy and $\Dopt{\sigma}$ for its infimum over deterministic $n$-query higher-order strategies. Causal combs form a subclass, so upper bounds obtained with causally ordered strategies and lower bounds proven for the full class apply to both optimizations.

For a qubit oracle we consider two conventions. Writing $U=e^{i\alpha}V$ with $V\in SU(2)$, the \emph{trace convention} $\str$ selects the representative satisfying $\Tr V\geq0$. On the boundary $\Tr V=0$, where both $V$ and $-V$ satisfy the inequality, we fix any measurable tie-breaking rule. This boundary corresponds to the rotations by angle $\pi$ in $SO(3)$, which form the cut locus $\mathcal C$ and have Haar measure zero; $\str$ is continuous away from $\mathcal C$. The trace convention is \emph{$SU(2)$-valued}, meaning that $\sigma(\cU)\in SU(2)$ for every channel. The second convention is $\sigma_0(\cU)=e^{-i\arg\bra{0}U\ket{0}}U$, which makes $\bra{0}U\ket{0}$ real and positive and is one of the canonical functions of Ref.~\cite{Gavorova2020}. It is $U(2)$-valued and discontinuous only where $\bra{0}U\ket{0}=0$, a set on which any measurable rule may be used. No convention is continuous everywhere \cite{Gavorova2020}.

\section{Matrix-attached targets: a tight ceiling}\label{sec:ceiling}

\begin{theorem}\label{thm:ceiling}
Let $\mu$ be a probability measure on $U(d)$ that is invariant under $U\mapsto e^{i\phi}U$ for every $\phi$. For every $n$ and every strategy $W$ in the process-matrix class,
\begin{equation}
\bar F=\int d\mu(U)\,F(J(\cU),U)\le\tfrac12 .
\end{equation}
The bound is attained with one query by classical control.
\end{theorem}

\begin{proof}
The phase-averaging and operator-norm argument is given in Appendix~\ref{app:matrix-proof}. The explicit one-query strategy that attains the bound is constructed there as well.
\end{proof}

Theorem~\ref{thm:ceiling} gives a tight quantitative bound for the matrix-attached target. It applies to every strategy in the stated process-matrix framework and does not rely on continuity assumptions or postselection. It also shows that indefinite causal order cannot improve the fidelity for this target. An optimal strategy is the channel that applies $\cs(e^{i\phi}U)$ with a uniformly random phase, which is known to be implementable with a single query \cite{TangWright2025}; optimal strategies are not unique. Theorem~\ref{thm:ceiling} states that, for a phase-invariant ensemble, nothing better is possible in average Choi fidelity. The theorem concerns the matrix-attached target only; targets defined by a fixed phase function are treated in Sec.~\ref{sec:gauge}, and worst-case error in Ref.~\cite{Gavorova2020}. The phase-invariance assumption is essential. It does not apply when the physical oracle supplies additional information that fixes the phase, as occurs, for example, when a known eigenvector and eigenvalue are available or when the oracle is extended to $\id\oplus U$ by adding a vacuum sector \cite{Araujo2014}. These cases lie outside the phase-invariant black-box setting considered here.

\section{Section-defined targets}\label{sec:gauge}

Throughout this section $d=2$ and $\mu$ is the Haar measure. We identify a qubit unitary channel with its rotation $R\in SO(3)$ and write $\varepsilon_n=\sin^2[\pi/(n+3)]$ for the infidelity of a covariant $n$-query learning protocol of the type introduced in Ref.~\cite{Bisio2010}, which is derived in Appendix~\ref{app:section-proof}.

\subsection{Trace convention: estimate and control}\label{sec:trace}

The estimate-and-control strategy is shown in Fig.~\ref{fig:strategy_cut}(a). The $n$ oracle uses are applied in parallel to a covariant probe, a covariant measurement returns an estimate $\widehat R$, and the known controlled operation $\cs\sigma(\widehat R)$ is applied to the stored global input. The strategy is parallel and therefore causally ordered. Let $\delta\in[0,\pi]$ denote the rotation angle of the estimation error $R^{-1}\widehat R$. For the trace convention the selected lift varies continuously away from the cut locus $\mathcal C$, so $\widehat V=\str(\widehat R)$ is the continuous continuation of the true representative $V$ unless the minimizing geodesic from $R$ to $\widehat R$ crosses $\mathcal C$ [Fig.~\ref{fig:strategy_cut}(b)]. We call this event $\mathsf X$. The Choi fidelity of the applied gate with the target is $\cos^4(\delta/4)$ on the complement of $\mathsf X$ and $\sin^4(\delta/4)$ on $\mathsf X$, where the selected lift has the wrong sign. The probability of $\mathsf X$ can be computed exactly: for a Haar-distributed oracle,
\begin{equation}
\Pr(\mathsf X\,|\,\delta)=\frac{\delta}{2\pi}
\label{eq:crossing-law}
\end{equation}
(Lemma~\ref{prop:cross} in Appendix~\ref{app:section-proof}). This gives the following result.

\begin{theorem}\label{thm:upper}
Let $\Dec$ denote the average infidelity of the parallel estimate-and-control strategy for the trace convention. For every $n\geq1$,
\begin{align}
\Dopt{\str}\leq\Dec
&\leq\frac12\sin\!\Big(\frac{\pi}{n+3}\Big)+\frac34\sin^2\!\Big(\frac{\pi}{n+3}\Big)
\nonumber\\
&\leq\frac{\pi}{2(n+3)}+\frac{3\pi^2}{4(n+3)^2},
\label{eq:upper_rate}
\end{align}
and exactly
\begin{equation}
\Dec=\E\big[1-\cos^4(\delta/4)\big]+\frac{1}{2\pi}\,\E\big[\delta\cos(\delta/2)\big].
\label{eq:exact_ec}
\end{equation}
\end{theorem}

The proof is given in Appendix~\ref{app:section-proof}. The bound (\ref{eq:upper_rate}) is smaller than $1$ for every $n\geq1$, and for $n\geq3$ it is smaller than the infidelity $11/16-2/(3\pi)\approx0.475$ of the query-free strategy that applies $\cs\id$; the exact infidelity (\ref{eq:exact_ec}) is below this value for every $n\geq1$. Evaluating Eq.~(\ref{eq:exact_ec}) with the error distribution of the learning protocol gives the leading behavior
\begin{equation}
\Dec\simeq\frac{2\,\Si(2\pi)}{\pi}\,\frac1n\approx\frac{0.903}{n},
\label{eq:leading}
\end{equation}
where $\Si$ is the sine integral. The error is dominated by the cut-crossing term; the smooth contribution $\E[1-\cos^4(\delta/4)]$ is of order $n^{-2}$. The convergence to Eq.~(\ref{eq:leading}) is slow: $n\,\Dec$ equals $0.967$ at $n=10$ and $0.923$ at $n=100$. Numerically, the two-term expression $2\,\Si(2\pi)/[\pi(n+3)]+\pi^2/[2(n+3)^2]$ reproduces the exact values to within $1\%$ for $n\geq20$.

\subsection{Lower bounds}\label{sec:lower}

The $1/n$ behavior is not an artifact of the estimate-and-control construction. The output channel of an $n$-query strategy can change with the oracle at a rate at most proportional to $n$ (Lemma~\ref{lem:cont} in Appendix~\ref{app:lower}), whereas the target jumps by a finite amount across the discontinuity of the convention. A strategy therefore cannot reproduce the jump, and the proofs show that for every strategy the infidelity is close to $1/2$ on a set of oracles whose Haar measure is of order $1/n$.

\begin{theorem}\label{thm:lowerSU2}
Let $\sigma$ be any $SU(2)$-valued phase convention for qubit channels. For every $n\geq1$ and every deterministic $n$-query higher-order strategy in the class defined in Sec.~\ref{sec:framework} and Appendix~\ref{app:process},
\begin{equation}
\bar\Delta_n=1-\bar F_\sigma\geq\frac{1}{4\pi(n+1)} .
\label{eq:lowerSU2}
\end{equation}
For the trace convention,
\begin{equation}
\Dopt{\str}\geq\frac{1}{2\pi n}\Big(1-\frac{1}{3n^2}\Big).
\label{eq:lower_trace}
\end{equation}
\end{theorem}

Theorems~\ref{thm:upper} and \ref{thm:lowerSU2} determine the scaling for the trace convention,
\begin{align}
\frac{1}{2\pi n}\Big(1-\frac{1}{3n^2}\Big)&\leq\Dopt{\str}
\nonumber\\
&\leq\frac{\pi}{2(n+3)}+\frac{3\pi^2}{4(n+3)^2},
\label{eq:sandwich}
\end{align}
so that $\Dopt{\str}=\Theta(1/n)$. A parallel, causally ordered strategy is optimal up to a constant factor in the leading coefficient; asymptotically, the factor is at most $\pi^2$ from Eq.~(\ref{eq:sandwich}) and at most $4\,\Si(2\pi)\approx5.7$ from Eq.~(\ref{eq:leading}). Because the lower bound holds for the full class of deterministic higher-order maps, strategies with indefinite causal order cannot improve the exponent.

For conventions that are not $SU(2)$-valued the same continuity argument gives a weaker but universal statement.

\begin{theorem}\label{thm:universal}
Let $\sigma$ be any phase convention for qubit channels. For every $n\geq1$ and every deterministic $n$-query higher-order strategy,
\begin{equation}
\bar\Delta_n\geq\frac{1}{50\,(n+1)^2}.
\label{eq:universal}
\end{equation}
\end{theorem}

Theorems~\ref{thm:lowerSU2} and \ref{thm:universal} are proven in Appendix~\ref{app:lower}. Both proofs establish bounds that hold pointwise in the channel and whose right-hand sides are continuous functions of the channel that do not depend on the convention. The theorems therefore hold for every convention for which $\bar F_\sigma$ is defined, irrespective of tie-breaking rules. Theorem~\ref{thm:universal} is an average-case, quantitative counterpart of the topological obstruction of Ref.~\cite{Gavorova2020}.

\subsection{A convention with faster decay}\label{sec:sigma0}

The gap between Eqs.~(\ref{eq:lowerSU2}) and (\ref{eq:universal}) is real: the achievable rate depends on the convention.

\begin{proposition}\label{prop:sigma0}
For the convention $\sigma_0(\cU)=e^{-i\arg\bra{0}U\ket{0}}U$, the parallel estimate-and-control strategy satisfies
\begin{align}
\bar\Delta_n&\leq\varepsilon_n\Big[\frac{11}4-\ln2+\ln\frac1{\varepsilon_n}\Big]
\nonumber\\
&\leq\frac{\pi^2}{(n+3)^2}\Big[\frac{11}4-\ln2+2\ln\frac{n+3}{\pi}\Big].
\label{eq:sigma0}
\end{align}
\end{proposition}

\begin{figure*}[t]
\includegraphics[width=0.92\textwidth]{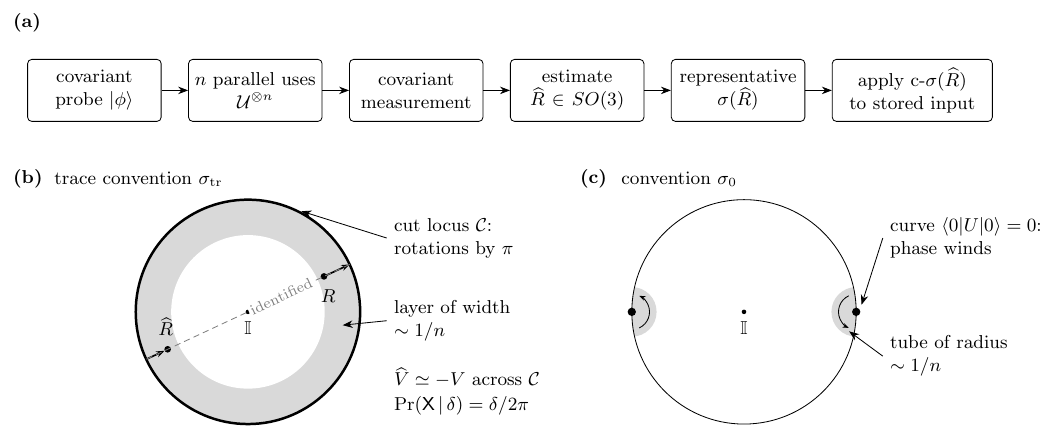}
\caption{Estimate-and-control and the geometry of phase conventions (schematic, not to scale). (a) The $n$ parallel oracle uses act on a covariant probe. A covariant measurement produces an estimate $\widehat R$, and the controlled operation of the selected representative $\sigma(\widehat R)$ is applied to the stored input. (b) Trace convention. $SO(3)$ is drawn as a ball of radius $\pi$ in axis-angle coordinates, with antipodal boundary points identified. The boundary is the cut locus $\mathcal C$ of rotations by $\pi$, across which the selected $SU(2)$ lift changes sign. An estimate $\widehat R$ on the other side of $\mathcal C$ produces an order-one controlled-gate error. This happens with probability $\delta/2\pi$ for an estimation error of angle $\delta$, hence predominantly for oracles within a distance of order $1/n$ of $\mathcal C$ (shaded). (c) Convention $\sigma_0$. The discontinuity is confined to the curve $\bra{0}U\ket{0}=0$ (dots: the point where the curve meets the plane of the drawing, which contains the $z$ axis; the two dots are identified), around which the phase winds; only a tube of radius of order $1/n$ (shaded) is affected.}
\label{fig:strategy_cut}
\end{figure*}

The proof is given in Appendix~\ref{app:sigma0}. The bound is smaller than $1$ for $n\geq3$ and exceeds the simulated infidelity of Table~\ref{tab:numbers} by a factor between $4$ and $8$. The difference between the two conventions is geometric. The trace convention is a two-valued lift of $SO(3)$ whose sign changes across the surface $\mathcal C$, of codimension one, and Theorem~\ref{thm:lowerSU2} shows that no $SU(2)$-valued convention avoids the corresponding cost. The convention $\sigma_0$ fixes a $U(1)$ phase, and its discontinuity is confined to the curve $\bra{0}U\ket{0}=0$, of codimension two, around which the phase winds [Fig.~\ref{fig:strategy_cut}(c)]. A layer of width of order $1/n$ around a surface has measure of order $1/n$, and a tube of radius of order $1/n$ around a curve has measure of order $1/n^2$, which matches the exponents in Eqs.~(\ref{eq:lowerSU2}) and (\ref{eq:universal}). The logarithm in Eq.~(\ref{eq:sigma0}) arises because a channel error $\delta$ produces a phase error of order $\delta/|\!\bra{0}U\ket{0}\!|$ near the curve. Table~\ref{tab:numbers} compares the bounds with the performance of the two protocols.

\begin{table}[b]
\caption{Average infidelity for $n$ queries. Columns 2--4 refer to the trace convention: the upper bound given by the first line of Eq.~(\ref{eq:upper_rate}), the exact value of Eq.~(\ref{eq:exact_ec}), and the lower bound of Eq.~(\ref{eq:lower_trace}). Column 5 is the infidelity of estimate-and-control with $\sigma_0$, obtained by Monte Carlo simulation ($3\times10^6$ samples), and column 6 is the universal lower bound of Eq.~(\ref{eq:universal}).}
\label{tab:numbers}
\begin{ruledtabular}
\begin{tabular}{rlllll}
 & \multicolumn{3}{c}{$\str$} & \multicolumn{1}{c}{$\sigma_0$} & \multicolumn{1}{c}{any $\sigma$}\\
$n$ & upper & exact & lower & protocol & lower\\
\hline
5   & 0.301  & 0.1804  & 0.0314  & 0.130   & $5.6\times10^{-4}$\\
10  & 0.163  & 0.0967  & 0.0159  & 0.0550  & $1.7\times10^{-4}$\\
20  & 0.0820 & 0.0483  & 0.0080  & 0.0195  & $4.5\times10^{-5}$\\
50  & 0.0323 & 0.0188  & 0.0032  & 0.0042  & $7.7\times10^{-6}$\\
100 & 0.0159 & 0.00923 & 0.0016  & 0.0012  & $2.0\times10^{-6}$\\
200 & 0.0079 & 0.00457 & 0.00080 & 0.00034 & $5.0\times10^{-7}$\\
\end{tabular}
\end{ruledtabular}
\end{table}

\section{Discussion}\label{sec:discussion}

The two kinds of target considered here represent distinct operational tasks. For the matrix-attached target, the phase of the matrix representative is not encoded in the channel supplied by the oracle. Theorem~\ref{thm:ceiling} quantifies the resulting limitation: phase averaging removes the interference term between the two control branches and imposes a tight fidelity ceiling of $1/2$. The result applies to every deterministic higher-order strategy in the process-matrix class specified in Sec.~\ref{sec:framework}; indefinite causal order cannot overcome the absence of a phase reference in this setting.

For section-defined targets the target is well defined for every channel, but no convention is continuous. Our results show that the price of this discontinuity is quantitative and depends on its geometry. The trace convention changes sign across a surface in $SO(3)$, and no $SU(2)$-valued convention can avoid a comparable jump. Because the output of an $n$-query strategy varies with the oracle at a rate at most proportional to $n$, the strategy cannot reproduce such a jump: its infidelity is close to $1/2$ on a set of oracles of measure of order $1/n$, which gives the lower bound $1/[4\pi(n+1)]$. The estimate-and-control strategy for the trace convention fails only when the estimate lands across the cut, which happens with probability exactly $\E[\delta]/2\pi$, and it matches the lower bound up to a constant. A convention that fixes a $U(1)$ phase can instead confine its discontinuity to a set of codimension two. The same continuity argument then forces a large error only on a set of measure of order $1/n^2$, which gives the universal bound $1/[50(n+1)^2]$, and estimate-and-control with $\sigma_0$ reaches this scaling up to a logarithm and a constant factor. This also clarifies why the average-case results do not contradict the worst-case topological obstruction \cite{Gavorova2020}: for every strategy the error is of order one on some set of oracles, but the measure of this set shrinks with $n$. A related interplay between a branch cut of the target and the limited rate at which the output of a query algorithm can vary underlies recent worst-case bounds for fractional powers of unknown unitaries \cite{Liu2026}.

The lower bounds rest only on the positivity of the process operator and on determinism, that is, on the fact that channels inserted in the slots are mapped to a channel. They therefore hold for strategies with indefinite causal order, which cannot change the exponents found here and could at most improve constants.

Several questions remain open. For the trace convention the optimal leading coefficient lies between $1/2\pi$ and $2\,\Si(2\pi)/\pi$. The probe used here minimizes $\varepsilon_n$ rather than the infidelity (\ref{eq:exact_ec}) itself, so the upper value is not optimized even within estimate-and-control strategies; for the estimation step, parallel strategies are known to be optimal even among strategies with indefinite causal order when the error function is covariant \cite{Hayashi2025}. Coherent strategies that do not estimate the oracle do better for small $n$: numerical semidefinite optimization over deterministic strategies yields infidelities of $0.254$ for $n=1$ and $0.156$ for $n=2$ for the trace convention, compared with $0.438$ and $0.332$ for estimate-and-control. Whether they improve the leading coefficient is not known. It is also open whether some convention, or a better strategy for $\sigma_0$, removes the logarithm in Eq.~(\ref{eq:sigma0}), and how probabilistic strategies or additional physical information about the oracle change the picture. Finally, the extension beyond qubits requires treating the $\mathbb Z_d$ monodromy of $SU(d)$ lifts and the discontinuity structure of phase conventions in higher dimensions.

\section{Conclusion}

We have determined how the choice of matrix representative limits the coherent control of an unknown unitary channel on average. For the matrix-attached target, every deterministic higher-order strategy has average Choi fidelity at most $1/2$, and this ceiling is attained by classical control. For section-defined qubit targets with an $SU(2)$-valued convention, the Haar-averaged infidelity of every strategy is at least $1/[4\pi(n+1)]$. For the trace convention a parallel estimate-and-control protocol has infidelity at most $\frac12\sin[\pi/(n+3)]+\frac34\sin^2[\pi/(n+3)]$, so the optimal infidelity for this convention is of order $1/n$. The cost is not universal: every convention obeys the bound $1/[50(n+1)^2]$, and the convention $\sigma_0$ achieves $O(n^{-2}\log n)$. All lower bounds hold for the full class of deterministic higher-order strategies, so indefinite causal order cannot change these exponents. Determining the optimal constants and extending the analysis to higher-dimensional channels and to probabilistic strategies are natural directions for future work.

\section*{Data availability}

The scripts used for the numerical evaluations reported in Table~\ref{tab:numbers} and for the semidefinite optimizations quoted in Sec.~\ref{sec:discussion} are available from the author upon reasonable request.

\appendix
\section{Proof of the matrix-attached fidelity ceiling}
\label{app:matrix-proof}

We give the phase-averaging argument in detail, including the normalization factors associated with the unnormalized Choi convention used in the main text. Let
\begin{equation}
|A\rangle\!\rangle
=\sum_{t=1}^{d}|0t\rangle_P|0t\rangle_F,
\qquad
|B_U\rangle\!\rangle
=\sum_{t=1}^{d}|1t\rangle_P
\bigl(|1\rangle\otimes U|t\rangle\bigr)_F .
\label{eq:AB-def}
\end{equation}
The Choi vector of the target controlled unitary is
\begin{equation}
|C_U\rangle\!\rangle=|A\rangle\!\rangle+|B_U\rangle\!\rangle.
\label{eq:CU-AB}
\end{equation}
The control labels in the input and output spaces make the two vectors orthogonal. Unitarity of $U$ gives
\begin{align}
\langle\!\langle A|A\rangle\!\rangle&=d, &
\langle\!\langle B_U|B_U\rangle\!\rangle
&=\sum_{t,t'}\langle t|t'\rangle
\langle t|U^\dagger U|t'\rangle=d,\label{eq:AB-norms}\\
\langle\!\langle A|B_U\rangle\!\rangle&=0.
\end{align}
Furthermore,
\begin{equation}
|B_{e^{i\phi}U}\rangle\!\rangle
=e^{i\phi}|B_U\rangle\!\rangle.
\label{eq:B-phase}
\end{equation}

Equation~(\ref{eq:J}) contains $U$ only through the operator $\dket{\bar U}\dbra{\bar U}$, which does not depend on the phase of $U$. The output Choi operator is therefore unchanged under
$U\mapsto e^{i\phi}U$:
\begin{equation}
J(\mathcal U_{e^{i\phi}U})=J(\mathcal U_U)\equiv J_U.
\label{eq:J-phase-invariant}
\end{equation}
For a fixed $U$, insert Eqs.~(\ref{eq:CU-AB}) and (\ref{eq:B-phase}) into the normalized Choi fidelity. One obtains
\begin{align}
(2d)^2 F(J_U,e^{i\phi}U)
={}&\langle\!\langle A|J_U|A\rangle\!\rangle
+\langle\!\langle B_U|J_U|B_U\rangle\!\rangle
\nonumber\\
&+e^{i\phi}\langle\!\langle A|J_U|B_U\rangle\!\rangle
\nonumber\\
&+e^{-i\phi}\langle\!\langle B_U|J_U|A\rangle\!\rangle.
\label{eq:fidelity-phase-expanded}
\end{align}
The phase-invariance of the measure permits averaging over the orbit $\{e^{i\phi}U:0\leq\phi<2\pi\}$. The last two terms in Eq.~(\ref{eq:fidelity-phase-expanded}) vanish because
\begin{equation}
\frac{1}{2\pi}\int_0^{2\pi}e^{\pm i\phi}\,d\phi=0.
\end{equation}
Thus the average fidelity can be written as
\begin{equation}
(2d)^2\bar F
=\int d\mu(U)\,
\Tr\!\left[J_U
\left(
|A\rangle\!\rangle\langle\!\langle A|
+|B_U\rangle\!\rangle\langle\!\langle B_U|
\right)\right].
\label{eq:phase-averaged-fidelity}
\end{equation}

To bound the integrand, define
\begin{equation}
Q_U=|A\rangle\!\rangle\langle\!\langle A|
+|B_U\rangle\!\rangle\langle\!\langle B_U|.
\end{equation}
The two vectors are orthogonal and each has squared norm $d$. Therefore $Q_U$ has two nonzero eigenvalues, both equal to $d$,
and
\begin{equation}
0\leq Q_U\leq d\,\id_{PF}.
\label{eq:Q-operator-bound}
\end{equation}
The output of a deterministic strategy is a trace-preserving channel from $P$ to $F$. In the unnormalized Choi convention,
\begin{equation}
\Tr J_U=\dim P=2d.
\label{eq:trace-J}
\end{equation}
Since $J_U\geq0$, Eqs.~(\ref{eq:Q-operator-bound}) and
(\ref{eq:trace-J}) imply
\begin{align}
\Tr(J_UQ_U)
&\leq d\,\Tr J_U
=2d^2.
\label{eq:TrJQ}
\end{align}
Substitution into Eq.~(\ref{eq:phase-averaged-fidelity}) gives
\begin{equation}
\bar F\leq\frac{2d^2}{(2d)^2}=\frac12.
\end{equation}
No assumption about the number of oracle calls or their causal ordering enters this estimate. The only strategy properties used are positivity, trace preservation of the induced channel, and the fact that the oracle interface depends on the channel rather than on a chosen matrix phase.

\subsection{A one-query strategy attaining the bound}

The bound is attainable with one query. Measure the control input in the computational basis. If the outcome is $0$, transmit the target system unchanged, feed a fixed state into the oracle slot, and discard the slot output. If the outcome is $1$, send the target system through the oracle once. Retain the classical control outcome as the output control. This is a valid one-slot deterministic strategy, although it destroys coherence between the two control sectors. Its Choi operator is
\begin{equation}
J_{\rm cl}(U)
=|A\rangle\!\rangle\langle\!\langle A|
+|B_U\rangle\!\rangle\langle\!\langle B_U|.
\label{eq:J-classical-attain}
\end{equation}
Using orthogonality and the norms in Eq.~(\ref{eq:AB-norms}),
\begin{align}
\langle\!\langle C_U|J_{\rm cl}(U)|C_U\rangle\!\rangle
&=|\langle\!\langle A|A\rangle\!\rangle|^2
+|\langle\!\langle B_U|B_U\rangle\!\rangle|^2
\nonumber\\
&=d^2+d^2=2d^2.
\end{align}
The normalized Choi fidelity is consequently
$F(J_{\rm cl}(U),U)=2d^2/(2d)^2=1/2$ for every $U$.
This proves tightness.

\section{Upper bound for the trace convention}
\label{app:section-proof}

We give the steps leading to Theorem~\ref{thm:upper}. The argument concerns a qubit unitary channel. Its action on Bloch vectors is a rotation
$R\in SO(3)$, and the trace convention selects one of the two $SU(2)$ representatives $V$ and $-V$. We use the geodesic distance on $SO(3)$ normalized so that the distance between
rotations whose relative rotation angle is $\delta$ is
$\delta\in[0,\pi]$.

\subsection{Learning error}

We use the parallel-storage and measure-and-rotate framework of Ref.~\cite{Bisio2010}. For completeness, we derive explicitly the finite-query covariant probe and its fidelity needed for the bound below. For $n$ parallel uses of an unknown $SU(2)$ unitary, decompose the representation $(\mathbb C^2)^{\otimes n}$ into spin sectors
$j=n/2,n/2-1,\ldots,j_{\min}$, where $j_{\min}=0$ for even $n$ and $j_{\min}=1/2$ for odd $n$. Let $d_j=2j+1$, and let $|I_j\rangle\rangle$ denote the unnormalized maximally entangled
vector on the spin-$j$ representation space and a reference system carrying a copy of it. The reference is an ancilla, since the multiplicity of the spin-$j$ sector in $(\mathbb C^2)^{\otimes n}$ can be smaller than $d_j$. A normalized covariant probe can be written as
\begin{equation}
|\phi\rangle=\sum_j a_j\frac{|I_j\rangle\rangle}{\sqrt{d_j}},
\qquad \sum_j |a_j|^2=1,
\label{eq:learning-probe}
\end{equation}
with the covariant estimation seed
$|\eta\rangle=\sum_j\sqrt{d_j}|I_j\rangle\rangle$.
The measurement has the elements $(g\otimes\id)|\eta\rangle\langle\eta|(g\otimes\id)^\dagger dg$, $g\in SU(2)$, where $g$ acts in the spin-$j$ representation on the first factor; they are normalized on the probe subspace by Schur's lemma. For an oracle with lift $V$ the outcome $g$ has density $|\sum_j a_j\chi_j(h)|^2$ with respect to the normalized Haar measure, where $h=V^{-1}g$ and $\chi_j$ is the spin-$j$ character. All sectors have the same parity, so this density is even under $h\mapsto-h$ and defines a distribution of the error rotation in $SO(3)$. We may take the coefficients real and nonnegative for
the maximizing eigenvector. 

For a relative rotation with Bloch-sphere angle $\delta$, the normalized channel fidelity is
\begin{equation}
f(h)=\frac{|\chi_{1/2}(h)|^2}{4}
=\cos^2\!\left(\frac{\delta}{2}\right)
=\frac{1+\chi_1(h)}{4}.
\label{eq:learning-cost}
\end{equation}
Character orthogonality and the Clebsch--Gordan rule imply
\begin{equation}
\int_{SU(2)}\chi_1(h)\chi_j(h)\chi_{j'}(h)\,dh
=\begin{cases}
1,& |j-j'|\leq 1\leq j+j',\\
0,&\text{otherwise},
\end{cases}
\end{equation}
where Haar measure is normalized. It follows that the average
learning fidelity is
\begin{equation}
\begin{aligned}
F_{\rm est}&=\frac{1+\boldsymbol a^{\mathsf T}M\boldsymbol a}{4},\\
M_{jj'}&=\begin{cases}
1,& |j-j'|\leq1\leq j+j',\\
0,&\text{otherwise}.
\end{cases}
\end{aligned}
\label{eq:path-fidelity}
\end{equation}
Thus the optimal coefficients are the normalized top eigenvector of $M$.

For odd $n$, all allowed sectors have $j\geq1/2$, so in the ordered spin basis $M$ is a path matrix with unit diagonal and unit entries between adjacent sectors. If there are $L=(n+1)/2$
sectors, its top eigenvector has components $a_k\propto\sin[(k+1)q]$, $k=0,\ldots,L-1$, with $q=\pi/(L+1)=2\pi/(n+3)$, and its largest eigenvalue is
$\lambda_{\max}=1+2\cos q$. For even $n$, the $j=0$ sector has a zero diagonal entry because spin $1$ does not occur in $0\otimes0$. Ordering the sectors as
$j=n/2,\ldots,1,0$, the matrix is the same path matrix except for this final diagonal entry. Writing $L=n/2+1$ and using $a_k\propto\sin[(k+1)q]$ in the recurrence, the final endpoint
condition is
\begin{equation}
(1+2\cos q)\sin(Lq)=\sin[(L-1)q],
\end{equation}
which is equivalent to $\sin[(L+\frac12)q]\cos(q/2)=0$ and has the smallest positive solution $q=\pi/(L+1/2)=2\pi/(n+3)$. For this $q$ all components are positive, so by the Perron--Frobenius theorem the eigenvalue $\lambda_{\max}=1+2\cos q$ is again the largest. Consequently, for either parity,
\begin{equation}
\begin{aligned}
F_{\rm est}&=\frac{1+\lambda_{\max}}4
=\cos^2\!\left(\frac{\pi}{n+3}\right),\\
\varepsilon_n&:=1-F_{\rm est}
=\sin^2\!\left(\frac{\pi}{n+3}\right).
\end{aligned}
\label{eq:app-learning}
\end{equation}
The covariant measurement makes the conditional distribution of the relative rotation $R^{-1}\widehat R$ independent of the true rotation $R$. Hence the conditional expectation of any function of the relative rotation, in particular
$\mathbb E[\sin^2(\delta/2)|R]$, is independent of $R$ and equals
$\varepsilon_n$.
The elementary chord inequality
\begin{equation}
\sin\!\left(\frac{\delta}{2}\right)\geq\frac{\delta}{\pi},
\qquad 0\leq\delta\leq\pi,
\label{eq:sin-linear}
\end{equation}
will be used below. In terms of $m=2j+1$ and $N=n+3$, the optimal amplitudes are $a_m=(2/\sqrt N)\sin(\pi m/N)$ with $m\in\{n+1,n-1,\ldots\}$. Writing the relative $SU(2)$ element with eigenvalues $e^{\pm i\omega}$, $\omega\in[0,\pi]$, and using $\chi_j=\sin(m\omega)/\sin\omega$ together with the Haar density $(2/\pi)\sin^2\omega$ of $\omega$, the error density becomes
\begin{equation}
p_n(\omega)=\frac2\pi\Big[\sum_m a_m\sin(m\omega)\Big]^2 .
\label{eq:omega-density}
\end{equation}
Summing the geometric series gives the closed form
\begin{equation}
p_n(\omega)=\frac{2\sin^2(2\pi/N)}{\pi N}\,
\frac{\sin^2(N\omega)}{[\cos2\omega-\cos(2\pi/N)]^2}
\label{eq:omega-closed}
\end{equation}
for either parity of $n$. The density is symmetric under $\omega\mapsto\pi-\omega$, and the rotation angle is $\delta=2\min(\omega,\pi-\omega)$.

\subsection{Haar distribution of the cut distance}

For the trace convention the discontinuity occurs at the set $\mathcal C$ of rotations with angle $\pi$. Let
\begin{equation}
s(R)=d_{SO(3)}(R,\mathcal C)
\end{equation}
be the distance of the true rotation to it.
A Haar-distributed qubit channel corresponds to a
Haar-distributed rotation in $SO(3)$. Write an $SU(2)$ lift as
\begin{equation}
V=\cos\!\left(\frac{\theta}{2}\right)\id
-i\sin\!\left(\frac{\theta}{2}\right)\,
\hat{\boldsymbol n}\cdot\btau,
\qquad 0\leq\theta\leq\pi,
\end{equation}
where $\hat{\boldsymbol n}$ is a unit vector. Haar measure on
$SU(2)\simeq S^3$ is proportional to the volume element
$\sin^2(\theta/2)\,d\theta\,d\Omega$. Normalizing it and
integrating over the sphere, whose solid angle is $4\pi$, gives
the rotation-angle density
\begin{equation}
p_\theta(\theta)=\frac{2}{\pi}
\sin^2\!\left(\frac{\theta}{2}\right).
\label{eq:haar-angle}
\end{equation}
For a rotation of angle $\theta$, a rotation by angle $\pi$
about the same axis is at geodesic distance $\pi-\theta$.
No other element of the cut locus is closer, because the lifts of
$\mathcal C$ form the equator of $S^3$, at geodesic distance
$(\pi-\theta)/2$ from the lift of $R$, and distances in $SO(3)$ are
twice those on $S^3$. Hence
$s(R)=\pi-\theta$. Changing variables therefore gives
\begin{equation}
p_s(s)=p_\theta(\pi-s)
=\frac{2}{\pi}\cos^2\!\left(\frac{s}{2}\right),
\qquad 0\leq s\leq\pi.
\label{eq:haar-cut-distance}
\end{equation}
This density is used in Appendix~\ref{app:lower}.

\subsection{Exact cut-crossing law}

Write the true representative as $V=w_0\,\id-i\,\boldsymbol w\cdot\btau$ with $(w_0,\boldsymbol w)\in S^3$ and $w_0\geq0$, and let
\begin{equation}
h=\cos\!\left(\frac{\delta}{2}\right)\id-i\sin\!\left(\frac{\delta}{2}\right)\hat{\boldsymbol n}\cdot\btau,\qquad 0\leq\delta\leq\pi,
\end{equation}
be the lift with nonnegative trace of the relative rotation $R^{-1}\widehat R$, so that $Vh$ is a lift of $\widehat R$. By covariance, $h$ is independent of $V$. The selected representative is $\widehat V=\str(\widehat R)=\pm Vh$, with the sign of $\Tr(Vh)$. The path $t\mapsto Vh^t$, $t\in[0,1]$, is the lift of the minimizing geodesic from $R$ to $\widehat R$. It is a great-circle arc of length $\delta/2\leq\pi/2$ on $S^3$ and meets the equator $\Tr=0$, which covers $\mathcal C$, at most once, and transversally except on a set of measure zero. Hence $\widehat V=-Vh$ if and only if the geodesic crosses $\mathcal C$, which is the event $\mathsf X$ of the main text.

\begin{lemma}\label{prop:cross}
For a Haar-distributed rotation $R$, $\Pr(\mathsf X\,|\,h)=\delta/2\pi$.
\end{lemma}

\begin{proof}
One has $\tfrac12\Tr(Vh)=w_0\cos(\delta/2)-(\boldsymbol w\cdot\hat{\boldsymbol n})\sin(\delta/2)$. For $(w_0,\boldsymbol w)$ uniform on $S^3$, the pair $(x,y)=(w_0,\boldsymbol w\cdot\hat{\boldsymbol n})$ is uniformly distributed on the unit disk, and conditioning on $w_0\geq0$ makes it uniform on the half disk $x\geq0$. In polar coordinates $(x,y)=r(\cos\varphi,\sin\varphi)$ with $|\varphi|\leq\pi/2$, the event $\Tr(Vh)<0$ reads $\cos(\varphi+\delta/2)<0$, that is, $\varphi>\pi/2-\delta/2$. This is a wedge of opening angle $\delta/2$ in a half disk of opening angle $\pi$.
\end{proof}

\subsection{Total infidelity: proof of Theorem~\ref{thm:upper}}

The strategy stores the global input and, after obtaining $\widehat R$, applies $\cs\widehat V$. To obtain a deterministic strategy for arbitrary channels in the slots, the measurement is completed by the element $\id-\Pi$, where $\Pi$ projects onto the probe subspace, and $\cs\id$ is applied on that outcome, which never occurs for unitary slots. Its output Choi operator is the average over the outcomes of $\dket{C_{\widehat V}}\dbra{C_{\widehat V}}$, and the fidelity is linear in the output Choi operator, so the average infidelity is the average of the infidelity of $\cs\widehat V$. On $\mathsf X^c$ the relative unitary $V^\dagger\widehat V=h$ has trace $2\cos(\delta/2)$, the trace of the product of the two controlled unitaries is $2+2\cos(\delta/2)$, and the normalized Choi fidelity is
\begin{equation}
F_{\rm ctrl}=\frac{|2+2\cos(\delta/2)|^2}{16}=\cos^4\!\left(\frac{\delta}{4}\right).
\label{eq:app-controlled-fidelity}
\end{equation}
On $\mathsf X$ one has $V^\dagger\widehat V=-h$ and $F_{\rm ctrl}=|2-2\cos(\delta/2)|^2/16=\sin^4(\delta/4)$. With Lemma~\ref{prop:cross},
\begin{align}
\Dec=\E\Big[&\Big(1-\frac{\delta}{2\pi}\Big)\Big(1-\cos^4\frac{\delta}{4}\Big)
\nonumber\\
&+\frac{\delta}{2\pi}\Big(1-\sin^4\frac{\delta}{4}\Big)\Big],
\end{align}
and $\cos^4x-\sin^4x=\cos2x$ gives Eq.~(\ref{eq:exact_ec}). For $x=\delta/4\in[0,\pi/4]$,
\begin{align}
1-\cos^4x&=\sin^2x\,(1+\cos^2x)
\nonumber\\
&\leq3\sin^2x\cos^2x=\frac34\sin^2\!\left(\frac{\delta}{2}\right),
\label{eq:quartic-bound}
\end{align}
because $(1+\cos^2x)/\cos^2x$ is increasing and equals $3$ at $x=\pi/4$. The first term of Eq.~(\ref{eq:exact_ec}) is therefore at most $\frac34\varepsilon_n$. For the second term, $\delta\cos(\delta/2)\leq\delta\leq\pi\sin(\delta/2)$ by Eq.~(\ref{eq:sin-linear}), and $\E[\sin(\delta/2)]\leq\sqrt{\varepsilon_n}$ by Jensen's inequality. Hence
\begin{equation}
\Dec\leq\frac12\sqrt{\varepsilon_n}+\frac34\varepsilon_n ,
\label{eq:app-final-bound}
\end{equation}
which is the first inequality of Eq.~(\ref{eq:upper_rate}); the second follows from $\sqrt{\varepsilon_n}=\sin[\pi/(n+3)]\leq\pi/(n+3)$. The protocol is an explicit parallel $n$-query strategy and therefore belongs to the causally ordered class. Since the optimal infidelity is no larger than the infidelity of any particular admissible strategy, Eq.~(\ref{eq:app-final-bound}) bounds the optimum over causal combs and over any larger class that contains them, including the deterministic higher-order class considered in the main text.

\subsection{Finite-$n$ evaluation and leading coefficient}

Lemma~\ref{prop:cross} gives $\Pr(\mathsf X)=\E[\delta]/2\pi$. With the density (\ref{eq:omega-density}), elementary integrals yield
\begin{align}
\E[\delta]&=\sum_{m,m'}a_mK_{mm'}a_{m'},
\nonumber\\
K_{mm'}&=\frac4\pi\big[c(m-m')-c(m+m')\big],
\end{align}
where $c(0)=\pi^2/8$, $c(k)=-2/k^2$ for $k\equiv2\pmod4$, and $c(k)=0$ for nonzero $k\equiv0\pmod4$. The exact values in Table~\ref{tab:numbers} were obtained by evaluating Eq.~(\ref{eq:exact_ec}) with this density.

For large $N=n+3$, Eq.~(\ref{eq:omega-closed}) shows that the density of $y=N\delta/2$ converges pointwise to
\begin{equation}
p_\infty(y)=\frac{4\pi\sin^2y}{(\pi^2-y^2)^2},\qquad y\geq0 ,
\end{equation}
where the density of $y$ on $[0,N\pi/2]$ is $(2/N)p_n(y/N)$. With $\cos(2y/N)-\cos(2\pi/N)=2\sin[(\pi+y)/N]\sin[(\pi-y)/N]$, the bounds $\sin x\geq2x/\pi$ on $[0,\pi/2]$, $|\sin Nx|\leq N|\sin x|$, and $\sin(2\pi/N)\leq2\pi/N$ show that this density is at most $\pi$ for $y\leq2\pi$ and at most $4\pi^5/(y^2-\pi^2)^2$ for $y\geq2\pi$, uniformly in $N\geq6$. Moments of order less than three therefore converge by dominated convergence.
Partial fractions give $\int_0^\infty y^2p_\infty(y)\,dy=\pi^2$, consistent with $\varepsilon_n\simeq\pi^2/N^2$, and
\begin{align}
\int_0^\infty y\,p_\infty(y)\,dy
&=\int_0^\infty\!\sin^2y\Big[\frac{1}{(y-\pi)^2}-\frac{1}{(y+\pi)^2}\Big]dy
\nonumber\\
&=2\int_0^\pi\frac{\sin^2u}{u^2}\,du=2\,\Si(2\pi).
\end{align}
Hence $\E[\delta]\simeq4\,\Si(2\pi)/N$ and $\Pr(\mathsf X)\simeq2\,\Si(2\pi)/(\pi N)$, while the first term of Eq.~(\ref{eq:exact_ec}) is of order $N^{-2}$ and the second term differs from $\Pr(\mathsf X)$ by $(1/2\pi)\E[\delta(1-\cos(\delta/2))]\leq\frac12\varepsilon_n$. This gives Eq.~(\ref{eq:leading}), in the sense that $n\,\Dec\to2\,\Si(2\pi)/\pi$. For comparison, the exact finite-$n$ expression gives $(n+3)\Pr(\mathsf X)=0.9028$ at $n=1000$.

\section{Deterministic higher-order maps and the quantum switch}
\label{app:process}

Define the normalized partial-trace projector
\begin{equation}
\Pi_{O_k}(X)=
\frac{\id_{O_k}}{d_{O_k}}\otimes\Tr_{O_k}(X),
\end{equation}
where the identity is reinserted in the original tensor position of
$O_k$. The Choi operator $W$ of the higher-order map acts on
$P\otimes I_1O_1\cdots I_nO_n\otimes F$.

\subsection{Normalization constraints}

Complete positivity of the map from the joint slot Choi operator to
the output Choi operator follows from $W\geq0$ through the standard
Choi representation. In the convention of Eq.~(\ref{eq:J}), the
transpose on the slot Choi operators is represented by the
complex-conjugated Choi vectors. Full transposition preserves the
trace-preserving tangent subspace, since
$\Tr_{O_k}(Y_k^T)=(\Tr_{O_k}Y_k)^T$.

Determinism requires that the induced map send every collection of
CPTP maps inserted into the slots to a CPTP map from $P$ to $F$.
To derive the normalization constraints, write each slot Choi
operator as
\begin{equation}
J_k=J_k^{(0)}+Y_k,\qquad
J_k^{(0)}=\frac{\id_{I_kO_k}}{d_{O_k}},
\qquad
\Tr_{O_k}Y_k=0.
\end{equation}
The reference operator $J_k^{(0)}$ is strictly positive.
Consequently, sufficiently small Hermitian perturbations $Y_k$
satisfying $\Tr_{O_k}Y_k=0$ preserve positivity. The CPTP Choi
operators therefore contain an open neighbourhood of $J_k^{(0)}$
in the affine space defined by the trace-preservation constraint.

For clarity, write the trace-preservation condition as the
operator identity on the global input space $P$,
\begin{equation}
\Tr_{F,IO}\!\left[
W\left(\id_{PF}\otimes\bigotimes_{k=1}^n J_k^{T}\right)
\right]=\id_P,
\label{eq:TP-polynomial}
\end{equation}
where the transpose is understood in the fixed basis used to
define the Choi isomorphism. The complex-conjugated Choi vectors
in Eq.~(\ref{eq:J}) implement this transpose convention. The
left-hand side is multilinear in the $J_k$. Expanding
$J_k=J_k^{(0)}+Y_k$ produces one coefficient for every subset
$S\subseteq\{1,\ldots,n\}$, with $Y_k$ appearing precisely for
$k\in S$. Since the perturbations in different slots are
independent and range over open neighbourhoods of zero in their
respective trace-zero subspaces of Hermitian operators, whose complex
span is the full kernel of $\Tr_{O_k}$, trace preservation for all CPTP
slot inputs requires each nonconstant multilinear coefficient
to vanish independently. The constant coefficient gives
\begin{equation}
\Tr_{F,IO}W=
\left(\prod_{k=1}^{n}d_{O_k}\right)\id_P,
\label{eq:process_constant}
\end{equation}
whereas every nonempty subset gives
\begin{equation}
\prod_{k\in S}(\id-\Pi_{O_k})\,
\Tr_{F,(IO)_{\bar S}}W=0.
\label{eq:process_subset}
\end{equation}
Here $\bar S$ denotes the complement of $S$. The map
$\Pi_{O_k}$ is the Hilbert--Schmidt orthogonal projector onto
operators proportional to the identity on $O_k$. Its complement
therefore projects onto the subspace of operators $Y_k$ satisfying
$\Tr_{O_k}Y_k=0$. Equation~(\ref{eq:process_subset}) is exactly
the statement that the coefficient tensor has zero contraction
with every product of allowed perturbations in the slots in $S$.

Conversely, Eqs.~(\ref{eq:process_constant}) and
(\ref{eq:process_subset}) eliminate every nonconstant coefficient
in the multilinear expansion and fix the constant coefficient to
$\id_P$. They therefore guarantee trace preservation for arbitrary
CPTP inputs in the slots. Together with $W\geq0$, these equations
characterize completely CP-preserving, deterministic higher-order
maps from $n$ CP slots to a global channel, in the present Choi
framework. This is the global-past/global-future version of the
process-matrix framework; see, for example,
Ref.~\cite{Wechs2021} for a detailed treatment and related
characterizations.

\subsection{Two-slot quantum switch}

We illustrate the normalization conditions with the two-slot
quantum switch. Let
\begin{equation}
P=C_I\otimes T_I,\qquad F=C_O\otimes T_O,
\end{equation}
where $C$ is a control qubit and $T$ is the target system. We use
the unnormalized maximally entangled vector
\begin{equation}
|\mathbb{I}\rangle_{XY}
=\sum_{j=1}^{d}|j\rangle_X|j\rangle_Y.
\end{equation}
Define the target-system link vectors
\begin{align}
|v_{A\prec B}\rangle
={}&|\mathbb{I}\rangle_{T_I A_I}
\otimes|\mathbb{I}\rangle_{A_O B_I}
\otimes|\mathbb{I}\rangle_{B_O T_O},\\
|v_{B\prec A}\rangle
={}&|\mathbb{I}\rangle_{T_I B_I}
\otimes|\mathbb{I}\rangle_{B_O A_I}
\otimes|\mathbb{I}\rangle_{A_O T_O}.
\end{align}
The global input-output representation of the quantum switch is
\begin{equation}
|w_{\mathrm{sw}}\rangle
=
|0\rangle_{C_I}|0\rangle_{C_O}
\otimes|v_{A\prec B}\rangle
+
|1\rangle_{C_I}|1\rangle_{C_O}
\otimes|v_{B\prec A}\rangle,
\label{eq:switchvector}
\end{equation}
with process operator
\begin{equation}
W_{\mathrm{sw}}
=|w_{\mathrm{sw}}\rangle\langle w_{\mathrm{sw}}|.
\end{equation}
There is no factor $1/\sqrt{2}$ in
Eq.~(\ref{eq:switchvector}), because the control is part of the
global input space $P$ and the map must act on an arbitrary
control input, rather than on a fixed initial control
superposition.

The operator $W_{\mathrm{sw}}$ is positive by construction.
Its deterministic action can also be checked directly. Let
$\{A_i\}$ and $\{B_j\}$ be Kraus operators for the two inserted
channels, with $\sum_i A_i^\dagger A_i=\sum_j B_j^\dagger
B_j=\id_T$. The switched channel has Kraus operators
\begin{equation}
L_{ij}
=|0\rangle\langle0|_C\otimes B_jA_i
+|1\rangle\langle1|_C\otimes A_iB_j .
\end{equation}
Indeed, $(\id_{PF}\otimes\dbra{\bar A_i}\otimes\dbra{\bar B_j})|w_{\mathrm{sw}}\rangle=\dket{L_{ij}}$, so these are the Kraus operators induced by $W_{\mathrm{sw}}$ through the link product.
The orthogonality of the control projectors eliminates
off-diagonal terms in $\sum_{ij}L_{ij}^\dagger L_{ij}$, and
trace preservation of the two inserted channels gives
\begin{align}
\sum_{ij}L_{ij}^\dagger L_{ij}
&=|0\rangle\langle0|_C\otimes
\sum_{ij}A_i^\dagger B_j^\dagger B_jA_i
\nonumber\\
&\quad+|1\rangle\langle1|_C\otimes
\sum_{ij}B_j^\dagger A_i^\dagger A_iB_j
=\id_C\otimes\id_T .
\end{align}
Thus the switch maps every pair of CPTP slot inputs to a CPTP
map from $P$ to $F$. By the necessity and sufficiency result
established above, its Choi operator therefore satisfies
Eqs.~(\ref{eq:process_constant}) and
(\ref{eq:process_subset}). In particular, for equal slot
dimensions,
\begin{equation}
\Tr_{F,A_IA_O,B_IB_O}W_{\mathrm{sw}}
=d^2\id_P.
\end{equation}

The off-diagonal terms between the two causal orders are present
in the full operator $W_{\mathrm{sw}}$. They vanish, however, when
tracing over $F$, because the two branches have orthogonal control
output states. Thus, the normalization equations do not remove
the coherence between the two orders from the process operator;
they constrain only the partial traces relevant to determinism.
When both slots contain the same unitary channel, as in the oracle
model of Sec.~\ref{sec:framework}, the bare switch outputs
$\id_C\otimes U^2$; it is shown here only to illustrate a member of
the strategy class that has no definite causal order.

\section{Continuity of deterministic strategies and lower bounds}
\label{app:lower}

\subsection{Continuity}

We write $\|\cdot\|_{\rm op}$, $\|\cdot\|_2$, and $\|\cdot\|_1$ for the operator, Hilbert--Schmidt, and trace norms.

\begin{lemma}\label{lem:cont}
Consider a deterministic $n$-slot higher-order map in the class of Appendix~\ref{app:process}, and let $d_P=\dim P$. For all unitary channels $\cU$ and $\cU'$ and arbitrary matrix representatives $U$ and $U'$ of them,
\begin{align}
\|J(\cU)-J(\cU')\|_1&\leq n\,d_P\,\|U-U'\|_{\rm op}\,\|U+U'\|_{\rm op}
\nonumber\\
&\leq2n\,d_P\,\|U-U'\|_{\rm op}.
\label{eq:continuity}
\end{align}
\end{lemma}

\begin{proof}
For operators $X_1,\ldots,X_n$ on the oracle space, let $\langle X|=\dbra{\bar X_1}\otimes\cdots\otimes\dbra{\bar X_n}$ on the slot spaces and define $Z(X_1,\ldots,X_n)=(\id_{PF}\otimes\langle X|)\,W^{1/2}$, which is linear in each $X_k$. By Eq.~(\ref{eq:J}), $ZZ^\dagger$ is the output Choi operator obtained when slot $k$ contains the completely positive map $\rho\mapsto X_k\rho X_k^\dagger$; in particular $J(\cU)=Z(U,\ldots,U)Z(U,\ldots,U)^\dagger$. Let $Z_k$ be $Z$ with $U'$ in the first $k$ slots and $U$ in the others, so that $Z_0Z_0^\dagger=J(\cU)$ and $Z_nZ_n^\dagger=J(\cU')$. From the identity $XX^\dagger-YY^\dagger=\frac12[(X-Y)(X+Y)^\dagger+(X+Y)(X-Y)^\dagger]$ and H\"older's inequality,
\begin{equation}
\|Z_{k-1}Z_{k-1}^\dagger-Z_kZ_k^\dagger\|_1\leq\|Z_{k-1}-Z_k\|_2\,\|Z_{k-1}+Z_k\|_2 .
\label{eq:hybrid}
\end{equation}
By linearity, $Z_{k-1}\mp Z_k$ is $Z$ with the operator $\Delta_\mp=U\mp U'$ in slot $k$ and unitaries in the other slots. Therefore $\|Z_{k-1}\mp Z_k\|_2^2$ is the trace of the output Choi operator obtained when slot $k$ contains the completely positive map $\rho\mapsto\Delta_\mp\rho\Delta_\mp^\dagger$ and the other slots contain unitary channels. Let $r=\|\Delta_\mp\|_{\rm op}$; the case $r=0$ is trivial. The operator $\Delta_\mp/r$ is a contraction and hence a Kraus operator of some channel $\mathcal K$, so the Choi operator of this map is bounded by $r^2$ times that of $\mathcal K$. Since $W\geq0$, the output Choi operator is monotone in each slot Choi operator when the other slots contain positive operators, and since the strategy is deterministic its trace equals $d_P$ when all slots contain channels. Hence $\|Z_{k-1}\mp Z_k\|_2^2\leq d_P\|U\mp U'\|_{\rm op}^2$. Inserting this into Eq.~(\ref{eq:hybrid}) and summing over $k$ gives the first inequality of Eq.~(\ref{eq:continuity}); the second follows from $\|U+U'\|_{\rm op}\leq2$.
\end{proof}

The proof uses only $W\geq0$ and the fact that the strategy maps arbitrary channels in the slots to a trace-preserving map. No causal structure is assumed, so the lemma holds for strategies with indefinite causal order.

For $d=2$ and a matrix $U\in U(2)$, write $J_U=J(\cU_U)$ and, with the vectors of Eq.~(\ref{eq:AB-def}), define
\begin{equation}
\eta(U)=\frac{\Tr[J_UQ_U]}{16},\qquad
\zeta(U)=\frac{\dbra{A}J_U\dket{B_U}}{8}.
\end{equation}

\begin{lemma}\label{lem:zeta}
(i) For every phase $\phi$, $F(J_U,e^{i\phi}U)=\eta(U)+{\rm Re}[e^{i\phi}\zeta(U)]$ with $|\zeta(U)|\leq\eta(U)\leq\frac12$. The infidelity with respect to any representative of $\cU$ is therefore at least $\frac12-|\zeta(U)|$.
(ii) $\zeta(e^{i\phi}U)=e^{i\phi}\zeta(U)$, and $\zeta$ is continuous on $U(2)$.
(iii) $|\zeta(U)-\zeta(U')|\leq(n+1)\|U-U'\|_{\rm op}$.
\end{lemma}

\begin{proof}
(i) Insert $\dket{C_{e^{i\phi}U}}=\dket{A}+e^{i\phi}\dket{B_U}$ into $F=\dbra{C}J\dket{C}/16$. The bound $\eta\leq\frac12$ is Eq.~(\ref{eq:TrJQ}), and $|\zeta|\leq\eta$ follows from $J_U\geq0$. (ii) $J_U$ depends only on the channel, and $\dket{B_{e^{i\phi}U}}=e^{i\phi}\dket{B_U}$ by Eq.~(\ref{eq:B-phase}); continuity follows from (iii). (iii) Write
\begin{align}
8[\zeta(U)-\zeta(U')]={}&\dbra{A}(J_U-J_{U'})\dket{B_U}
\nonumber\\
&+\dbra{A}J_{U'}\big(\dket{B_U}-\dket{B_{U'}}\big).
\end{align}
Since $J_U-J_{U'}$ is Hermitian and traceless, Lemma~\ref{lem:cont} with $d_P=4$ gives
\begin{equation}
\|J_U-J_{U'}\|_{\rm op}\leq\tfrac12\|J_U-J_{U'}\|_1\leq4n\|U-U'\|_{\rm op}.
\end{equation}
With $\|\dket{A}\|=\|\dket{B_U}\|=\sqrt2$, the first term is at most $8n\|U-U'\|_{\rm op}$. For the second, $\|J_{U'}\|_{\rm op}\leq\Tr J_{U'}=4$ and $\|\dket{B_U}-\dket{B_{U'}}\|=\|U-U'\|_2\leq\sqrt2\|U-U'\|_{\rm op}$, which gives at most $8\|U-U'\|_{\rm op}$.
\end{proof}

\subsection{Proof of Theorem~\ref{thm:lowerSU2}}

Fix $\tilde g\in SU(2)$ covering $g\in SO(3)$ and consider the closed loop of channels $t\mapsto gR_z(t)$, $t\in[0,2\pi)$, where $R_z(t)$ is the rotation by $t$ about the $z$ axis. Its continuous lift is $\tilde V(t)=\tilde g\,e^{-it\tau_z/2}$. Set $f(t)={\rm Re}\,\zeta(\tilde V(t))$ for $t\in\mathbb R$. Because $\tilde V(t+2\pi)=-\tilde V(t)$, Lemma~\ref{lem:zeta}(ii) gives $f(t+2\pi)=-f(t)$, so the continuous function $f$ has a zero $t_0$. By Lemma~\ref{lem:zeta}(iii) and $\|\tilde V(t)-\tilde V(t')\|_{\rm op}=2|\sin[(t-t')/4]|\leq|t-t'|/2$,
\begin{equation}
|f(t)|\leq\tfrac12(n+1)|t-t_0| .
\end{equation}
Since $f(t_0+2\pi k)=0$ for every integer $k$, the bound also holds with $|t-t_0|$ replaced by ${\rm dist}(t,t_0)=\min_k|t-t_0-2\pi k|$, the distance on the circle. An $SU(2)$-valued convention selects $\pm\tilde V(t)$. By Lemma~\ref{lem:zeta}(i) with $\phi\in\{0,\pi\}$, $F(J,\pm\tilde V(t))=\eta\pm f(t)\leq\frac12+|f(t)|$, so whichever sign is selected the infidelity at $gR_z(t)$ is at least $\frac12-|f(t)|\geq\frac12[1-(n+1)\,{\rm dist}(t,t_0)]$. Averaging over the loop and using that the infidelity is nonnegative,
\begin{align}
\frac{1}{2\pi}\int_0^{2\pi}\!(1-F)\,dt
&\geq\frac{1}{\pi}\int_0^{1/(n+1)}\frac{1-(n+1)r}{2}\,dr
\nonumber\\
&=\frac{1}{4\pi(n+1)} .
\end{align}
If $g$ is Haar distributed and $t$ is uniform, $gR_z(t)$ is Haar distributed, so averaging over $g$ gives Eq.~(\ref{eq:lowerSU2}). Only Lemmas~\ref{lem:cont} and \ref{lem:zeta} were used, so the bound holds for the whole deterministic higher-order class.

\emph{Trace convention.} For $\str$ the constant can be improved by pairing $U$ with $U^\dagger$. The pairing preserves the Haar measure and the cut distance $s$, and $\str(\cU^\dagger)=V^\dagger$ for $V=\str(\cU)$ away from the cut locus. With rotation angle $\theta=\pi-s$, the normalized target vectors have overlap $\frac14[2+\Tr(V^{\dagger2})]=\sin^2(s/2)$. Apply Lemma~\ref{lem:cont} to the representatives $V$ of $\cU$ and $-V^\dagger$ of $\cU^\dagger$: since $\|V+V^\dagger\|_{\rm op}=2\cos(\theta/2)=2\sin(s/2)$ and $\|V-V^\dagger\|_{\rm op}=2\sin(\theta/2)=2\cos(s/2)$, one finds $\|J_U-J_{U^\dagger}\|_1\leq8n\sin s$, and therefore $|F(J_U,V)-F(J_{U^\dagger},V)|\leq n\sin s$. Let $a$ and $a'$ be the infidelities at $U$ and $U^\dagger$. Then $F(J_{U^\dagger},V)\geq1-a-n\sin s$, while $F(J_{U^\dagger},V)+F(J_{U^\dagger},V^\dagger)\leq1+\sin^2(s/2)$ for two pure targets with that overlap. Hence $a+a'\geq\cos^2(s/2)-n\sin s$. Since $\bar\Delta_n=\frac12\E[a+a']$, we use this bound for $s\leq1/n$, where it is valid though not everywhere positive, and $a+a'\geq0$ for $s>1/n$. With the density (\ref{eq:haar-cut-distance}) and $x=s/2$,
\begin{align}
\bar\Delta_n&\geq\frac2\pi\int_0^{1/2n}\!\big[\cos^4x-2n\sin x\cos^3x\big]dx
\nonumber\\
&\geq\frac2\pi\int_0^{1/2n}\!\big[1-2x^2-2nx\big]dx
\nonumber\\
&=\frac{1}{2\pi n}\Big(1-\frac{1}{3n^2}\Big),
\end{align}
which is Eq.~(\ref{eq:lower_trace}).

\subsection{Proof of Theorem~\ref{thm:universal}}

The lifts of the rotations by $\pi$ are $i\,\hat{\boldsymbol n}\cdot\btau$ with $\hat{\boldsymbol n}\in S^2$. For fixed $\tilde g\in SU(2)$ the map $\hat{\boldsymbol n}\mapsto\zeta(\tilde g\,i\,\hat{\boldsymbol n}\cdot\btau)$ is continuous from $S^2$ to $\mathbb C\cong\mathbb R^2$ and, by Lemma~\ref{lem:zeta}(ii), odd. By the Borsuk--Ulam theorem \cite{Matousek2003} it vanishes at some $\hat{\boldsymbol n}_0$. For $\hat{\boldsymbol n}$ at angle $\gamma$ from $\hat{\boldsymbol n}_0$, $\|i\hat{\boldsymbol n}\cdot\btau-i\hat{\boldsymbol n}_0\cdot\btau\|_{\rm op}=2\sin(\gamma/2)\leq\gamma$, so $|\zeta|\leq(n+1)\gamma$ by Lemma~\ref{lem:zeta}(iii). Since $|\zeta|$ is even in $\hat{\boldsymbol n}$, $\gamma$ may be taken as the angle to $\pm\hat{\boldsymbol n}_0$, which for uniformly distributed $\hat{\boldsymbol n}$ has density $\sin\gamma$ on $[0,\pi/2]$. By Lemma~\ref{lem:zeta}(i), for any convention and with $\gamma_*=1/[2(n+1)]\leq\frac14$,
\begin{align}
\E_{\hat{\boldsymbol n}}[1-F]
&\geq\int_0^{\gamma_*}\!\Big[\frac12-(n+1)\gamma\Big]\sin\gamma\,d\gamma
\nonumber\\
&\geq\frac{\sin\gamma_*}{\gamma_*}\,\frac{\gamma_*^2}{12}\geq\frac{1}{50(n+1)^2}.
\end{align}
If $g$ is Haar distributed and $\hat{\boldsymbol n}$ is uniform, the rotation $g\,R_{\hat{\boldsymbol n}}(\pi)$ is Haar distributed, which proves Eq.~(\ref{eq:universal}).

\begin{remark}
A nowhere-vanishing $\zeta$ would define a continuous map $U(2)\to\mathbb C\setminus\{0\}$ that is homogeneous of degree one in the phase, which does not exist \cite{Gavorova2020}. The argument above locates a zero of $\zeta$ on every translate of $\mathcal C$, which turns this obstruction into a lower bound on the Haar-averaged infidelity.
\end{remark}

\section{The convention $\sigma_0$}
\label{app:sigma0}

We prove Proposition~\ref{prop:sigma0}. Use the estimator of Appendix~\ref{app:section-proof} and apply $\cs\sigma_0(\widehat{\cU})$. Let $V$ be an $SU(2)$ lift of the oracle, $\widehat V=Vh$, $\alpha=\arg V_{00}$, and $\hat\alpha=\arg\widehat V_{00}$, so that $\sigma_0(\cU)^\dagger\sigma_0(\widehat{\cU})=e^{i\kappa}h$ with $\kappa=\alpha-\hat\alpha$ and $\Tr h=2\cos(\delta/2)$. The Choi fidelity is $F_{\rm ctrl}=|2+2e^{i\kappa}\cos(\delta/2)|^2/16$, and therefore
\begin{align}
1-F_{\rm ctrl}&=\Big(1-\cos^4\frac\delta4\Big)+\cos\frac\delta2\,\sin^2\frac\kappa2
\nonumber\\
&\leq\frac34\sin^2\frac\delta2+\sin^2\frac\kappa2 ,
\label{eq:sigma0-split}
\end{align}
where the inequality uses Eq.~(\ref{eq:quartic-bound}).
Since $|\widehat V_{00}-V_{00}|\leq\|h-\id\|_{\rm op}=2\sin(\delta/4)\equiv\xi$, the angle $\kappa$ between $V_{00}$ and $\widehat V_{00}$ is controlled by $\xi$ and $u=|V_{00}|^2$. If $\xi^2\leq u$, then $|\kappa|\leq\pi/2$ and $|\sin\kappa|\leq\xi/\sqrt u$, so that $\sin^2(\kappa/2)\leq\frac12\sin^2\kappa\leq\xi^2/(2u)$; otherwise we use $\sin^2(\kappa/2)\leq1$. Under the Haar measure $u$ is uniform on $[0,1]$ and independent of $h$. Averaging this bound over $u$ gives $\xi^2[1+\frac12\ln(1/\xi^2)]$ for $\xi^2\leq1$ and $1$ for $1<\xi^2\leq2$, and in both cases
\begin{equation}
\E_u\sin^2\frac\kappa2\leq G(\xi^2),\qquad G(x)=x\,\big[1+\tfrac12\ln(1/x)\big],
\end{equation}
where $G$ is concave and increasing on $(0,2]$. Using $\xi^2=4\sin^2(\delta/4)\leq2\sin^2(\delta/2)$ and Jensen's inequality, $\E\,G(\xi^2)\leq G(2\varepsilon_n)=\varepsilon_n[2-\ln2+\ln(1/\varepsilon_n)]$. The first term of Eq.~(\ref{eq:sigma0-split}) contributes at most $\frac34\varepsilon_n$, which gives the first inequality of Eq.~(\ref{eq:sigma0}). The second follows because $x[\frac{11}4-\ln2+\ln(1/x)]$ is increasing for $x\leq1$ and $\varepsilon_n\leq\pi^2/(n+3)^2<1$. Numerically, the protocol gives $\bar\Delta_n\approx2.6\,n^{-2}\ln n$ for $n$ between $20$ and $200$ (Table~\ref{tab:numbers}); this fit describes the range of the table and is not the asymptotic coefficient.

\end{document}